\documentclass[a4paper]{IEEEtran}

\usepackage{amsmath, amssymb, amsfonts, bm}
\usepackage{xcolor}
\usepackage{amsthm}
\usepackage{amsmath}
\usepackage{amssymb}
\usepackage{graphicx}
\usepackage{enumitem}
\usepackage{tikz}
\usepackage{circuitikz}
\usepackage{hyperref}
\tikzset{
    american resistors,
    american inductors,
    american voltages,
    american currents
}
\usepackage{enumitem}

\newtheorem{lemma}{Lemma}

\usepackage{fancyhdr}
\begin{document}

\title{Power-SNR Matching Tradeoffs for\\ Electrically Small Chu Antennas}
\author{
\IEEEauthorblockN{Nathaniel Paul Epperson$^1$, Robert W. Heath$^2$, Mohamed Akrout$^1$}\\
\IEEEauthorblockA{$^1$\textit{EECS Department}, \textit{University of Tennessee}, Knoxville, TN, USA, \\ $^2$\textit{ECE Department}, \textit{University of California San Diego}, San Diego, CA, USA \\
neppers2@tennessee.edu, rwheathjr@ucsd.edu, mohamed.akrout@tennessee.edu}
}
\maketitle
\thispagestyle{empty}

\begin{abstract}
The design of the RF front end is critical to the performance of any receiver system. By sensitivity matching, a designer can get the optimal tradeoff between SNR and power matching to obtain a more optimized system. This paper extends the sensitivity matching framework to antennas with electrical sizes using equivalent circuits of Chu's antennas with the goal of determining their minimum feasible size for matching. For a lossless antenna at a single frequency, the problem is size-invariant. When antenna losses and bandwidth limitations are introduced using Chu's theory, there exists a minimum feasible size for any given system. Using the measured LNA parameters of a published sensitivity-matched receiver, the framework agrees with its measured noise figure to within 0.03 dB, and the closed-form size limits for the first electric and magnetic modes are confirmed against a numerical solution of the model over four decades of SNR margin.
\end{abstract}

\vspace{-0.1cm}
\section{Introduction}
\subsection{Background and Motivation}

The performance of a wireless receiver system relies critically on the radio frequency (RF) front-end, specifically the co-design of the antenna, matching network, and low-noise amplifier (LNA) \cite{bories2007performances}. The physical dimensions of the antenna dictate fundamental performance bounds, primarily governed by the Chu limit \cite{chu1948paper,shyianov2021achievable}. By bounding all radiating elements within a minimum sphere of radius $a$, Chu established that an electrically small antenna faces an unavoidable physics-based tradeoff between its physical size, quality factor $Q$, and available fractional bandwidth.

Incorporating Chu antennas with the receiver chain requires a matching network that addresses a classic design conflict \cite{loghmannia2021broadband}: maximizing power transfer versus minimizing the noise figure (NF). Traditional power matching maximizes the signal amplitude reaching the automatic gain control (AGC) and analog-to-digital converter (ADC), ensuring the signal meets the hardware's minimum detection threshold but fundamentally degrades the signal-to-noise ratio (SNR) \cite{razavi2012rf}. Conversely, strict noise matching optimizes the SNR but yields suboptimal power gain. To balance these competing objectives, \textit{sensitivity matching} was proposed as an optimization framework to determine the precise network parameters needed to balance these competing requirements \cite{LehmeyerMatching}. This framework provides a closed-form solution that simultaneously satisfies the minimum SNR dictated by the modulation format and the threshold signal amplitude required by the ADC. The solution also accounts for the stochastic noise parameters of the LNA. When component losses and the Chu limit are incorporated into the sensitivity matching framework, the optimal matching network and the minimum feasible antenna size can be jointly determined, which is the central focus of this work. What follows from this is a floor on antenna size, below which no matching network makes the specification feasible.\vspace{-0.1cm}

\subsection{Contribution}

The contributions of this paper are summarized as follows:
\begin{itemize}[leftmargin=*]
    \item {We make the electrical size of a Chu antenna an explicit variable in the sensitivity matching framework to determine the minimum feasible size for matching.}
    \item {We show that the antenna loss and Chu bandwidth limit set a minimum feasible size.}
    \item {We derive the minimum size closed-form solutions for the TE$_1$ and TM$_1$ modes, verified against a numerical solution of the same model.}
\end{itemize}

\section{Background on Sensitivity Matching}\label{sec:sensitivity-matching}
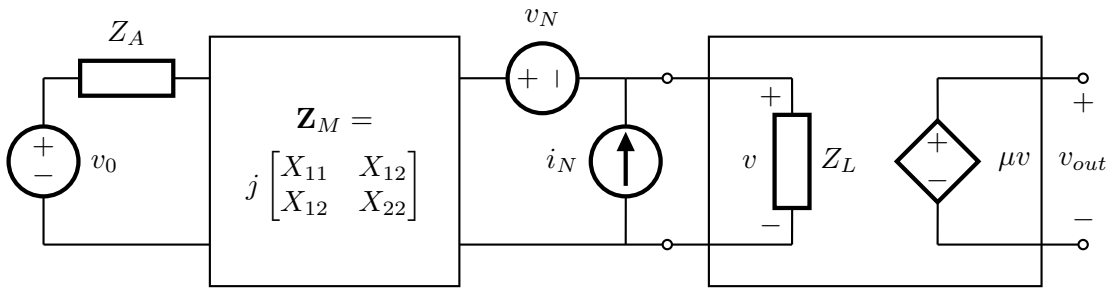
\begin{figure}[h!]
\centering
\begin{tikzpicture}[scale=0.55, transform shape, european resistors]
\def\ybot{0}
\def\ytop{2}
\def\ymid{1}

\draw (0, \ytop) to[V, l=$v_0$] (0,\ybot) ;
\draw (0, \ytop) to[R, l=$Z_A$] (2,\ytop) ;
\draw (0, \ybot) -- (2,\ybot) ;

\draw (2,\ybot - 0.5) rectangle (5,\ytop + 0.5) ;
\node at (3.5, \ymid+0.5) {$\mathbf{Z}_M =$} ;
\node at (3.5, \ymid-0.3) {$j\begin{bmatrix}
                            X_{11} & X_{12} \\
                            X_{12} & X_{22}
                            \end{bmatrix}$} ;

\draw (5,\ytop) to[V, l=$v_N$] (7,\ytop) ;
\draw (7,\ytop) -o (7.5,\ytop) ;
\draw (7,\ybot) to[I, l=$i_N$] (7,\ytop) ;
\draw (7,\ytop) to[open, -o] (7.5,\ytop) ;
\draw (7,\ybot) to[open, -o] (7.5,\ybot) ;
\draw (5,\ybot) -o (7.45,\ybot) ;
\draw (7.55,\ybot) -- (9,\ybot) ;
\draw (7.55,\ytop) -- (9,\ytop) ;
\draw (9,\ytop) to[R, l=$Z_L$, v=$v$] (9,\ybot) ;

\draw (8, \ybot - 0.5) rectangle (12,\ytop + 0.5) ;

\draw (10.75,\ytop) to[cV=$\mu v$] (10.75,\ybot) ; 
\draw (10.75,\ytop) -- ++(1.75,0) (12.5,\ytop) 
    to[open, v=$v_{out}$, o-o] (12.5,\ybot) -- ++(-1.5,0) -- (10.75,\ybot);

\end{tikzpicture}
\caption{Circuit model for the antenna, matching twoport, and LNA.}
\vspace{-0.1cm}
\label{fig:circuitmodelbase}
\end{figure}

Sensitivity matching finds the optimal balance between SNR-matching and power-matching. Attempting to implement both at the same time is infeasible \cite{LehmeyerMatching}. Therefore, the optimal strategy is to balance the two matching techniques by ensuring that the minimum required SNR, $\text{SNR}_\text{min}$, and minimum required signal level at the output of the LNA, $V_\text{min}$, are both met with the smallest possible antenna desired signal voltage \cite{LehmeyerMatching}. Related to the imposed requirements are parameters dependent on the design of the circuit: the noise figure NF and the gain between the open-circuit voltage at the antenna and the output of the LNA, denoted $A$. The matching network to be optimized is described by the impedance matrix
\begin{equation}\label{eq:matchingimpedancematrix}
    \textbf{Z}_M=j\begin{bmatrix}
                    X_{11} & X_{12} \\
                    X_{12} & X_{22}
                 \end{bmatrix}.
\end{equation}
A circuit model is needed to determine NF and $A$ as functions of circuit parameters. The model is developed in \cite{LehmeyerMatching} and is shown in Fig. \ref{fig:circuitmodelbase}.\vspace{-0.4cm}

Given this circuit model, NF and $A$ can now be expressed using the antenna and LNA circuit. The required power level denoted by $\alpha$ is obtained after normalizing $V_\text{min}$ by the thermal noise of the antenna:
\begin{equation}\label{eq:alpha}
    \alpha = \frac{V_\text{min}^2}{4kT_A\Delta fR_A}.
\end{equation}
The aforementioned constraints on the SNR and power conditions are then rewritten as
\begin{subequations}\label{eq:thresholdconditions}
\begin{align}
    \text{SNR} > \text{SNR}_\text{min} \\
    \frac{\text{E}[|v_\text{out}|^2]}{4kT_A\Delta fR_A} \ge \alpha.
\end{align}
\end{subequations}
These two conditions can be combined and written in terms of the complex envelope of the antenna's open circuit voltage $v_0$, as well as NF and the absolute square of the gain $|A|^2$:
\begin{equation}\label{eq:maxSNRalphaequation}
    \frac{\text{E}[|v_{0}|^2]}{4kT_A\Delta fR_A} \ge \text{max}\left(\text{SNR}_\text{min} \cdot \text{NF}, \frac{\alpha}{|A|^2}-\text{NF}\right),
\end{equation}
which must hold for proper receiver operation \cite{LehmeyerMatching}. The matching strategy that should be used is the one where the right side of \eqref{eq:maxSNRalphaequation} is minimum. If $\alpha\to0$, or in other words the designer does not care about the signal level, then SNR matching is the desired strategy. If $\alpha$ is large, then power matching is desired. Using either strategy alone is not generally optimal. The best performance lies in the intermediate regime, where sensitivity matching becomes most beneficial. To determine the optimal matching network, the worst-case condition expressed as $\text{max}\left(\text{SNR}_\text{min} \cdot \text{NF}, \frac{\alpha}{|A|^2}-\text{NF}\right)$ is minimized over the matching network:
\begin{equation}\label{eq:lehmeyerminimax}
    \min_{\textbf{Z}_M}\max\left(\text{SNR}_\text{min}\cdot\text{NF}, \frac{\alpha}{|A|^2}-\text{NF}\right)
\end{equation}

We write the equivalent antenna impedance $Z_A = R_A + jX_A$ \footnote{This is denoted as the generator $Z_G=R_G+jX_G$ with transformed source impedance $Z_G'=R_G'+jX_G'$ in \cite{LehmeyerMatching}.}, replaced by the transformed source presented to the input of the LNA given by 
\begin{subequations}\label{eq:ZAprime}
\begin{align}
    Z_A' = \frac{X_{12}^2}{R_A + j(X_{11}+X_A)}+jX_{22} \\
    v_0' = v_0\frac{jX_{12}}{R_A + j(X_{11}+X_A)}.
\end{align}
\end{subequations}
Let $R_N$ denote the equivalent noise resistance of the LNA, $\rho$ the correlation coefficient between its noise voltage and noise current, and $\beta=\textrm{E}[|i_N|^2]$. These parameters must be known to determine NF.
Analysis of the circuit leads to
\begin{equation}\label{eq:squaredmaggain}
    \left|\frac{v_{\text{out}}}{v_0}\right|^2 = |A|^2 = \mu^2\frac{R_A'}{R_A}\cdot\left|\frac{Z_L}{Z_L+Z_A'}\right|^2
\end{equation}
and
\begin{equation}\label{eq:noisefigure}
    \text{NF} = 1+\frac{\beta}{4kT_AR_A'}\Big(R_N^2(1-|\rho|^2)+|Z_A'-\rho R_N|^2\Big).
\end{equation}
With these expressions, it is now possible to formulate the optimization. Adding NF to both sides and defining $c = \text{SNR}_\text{min} + 1$, the minimax problem \eqref{eq:lehmeyerminimax} can be reformulated as:
\begin{equation}\label{eq:treformulation}
    \text{min} \;t\;\text{s.t.} \; c\cdot\text{NF}\leq t, \; \frac{\alpha}{|A|^2}\leq t,
\end{equation}

\begin{figure}[t]
\vspace{-0.4cm}
\begin{minipage}[b]{0.98\linewidth}
  \centering
  \centerline{\includegraphics[scale=1]{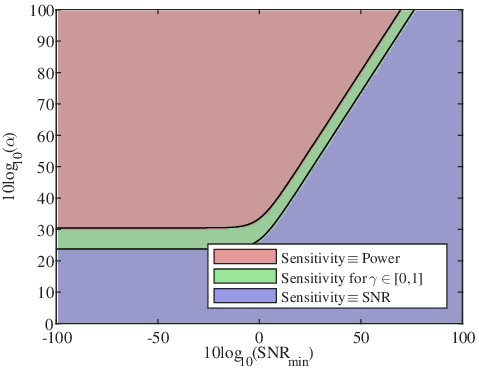}}
\end{minipage}
\vspace{-0.2cm}
\caption{Matching regions shown with power and SNR matching as special cases of sensitivity matching. Plot generated using parameters from \cite{LehmeyerMatching}.}
\label{fig:regionheatmaps}
\vspace{-0.3cm}
\end{figure}

Here, $\max (c\cdot\text{NF},\alpha/|A|^2)$ is the design cost. Note that as NF depends on $Z'_A$, adding NF to both sides preserves feasibility but changes the objective. This caveat matters when the binding constraint is $\alpha/|A|^2-\text{NF}$, which is when power matching is desirable. In this case the branch decreases with NF since amplified noise counts towards the output level. Problem \eqref{eq:lehmeyerminimax} may trade gain for noise while \eqref{eq:treformulation} cannot. The difference vanishes at the SNR-matched and balanced optima and is confined to specifications just beyond the sensitivity-power boundary in Fig.~\ref{fig:regionheatmaps} with a relaxed SNR requirement, where amplified noise can supply part of the required output level.

The Lagrangian 
\begin{equation}\label{eq:innerlagrangian}
    L(t,\lambda_1,\lambda_2)=t+\lambda_1\left(c\cdot \text{NF}-t\right)+\lambda_2\left(\frac{\alpha}{|A|^2}-t\right)
\end{equation}
with $\lambda_1,\lambda_2\geq 0$ is minimized with respect to $t$ and maximized with respect to $\lambda_1,\lambda_2$ to accommodate the constraints. Following \cite{LehmeyerMatching}, the stationarity conditions of the Lagrangian give $R'_A$ and $X'_A$ as functions of a weight $\gamma$ that combines the multipliers:
\begin{equation}\label{eq:gamma}
    \gamma = \frac{\frac{\lambda_1c\beta}{4kT_A}}{\frac{\lambda_1c\beta}{4kT_A}+\frac{\lambda_2\alpha R_A}{\mu^2|Z_L|^2}}.
\end{equation}
Three cases shown in Fig. \ref{fig:regionheatmaps} emerge from the optimization, reflecting the three matching regimes. $\gamma=1$ ($t = c\cdot \text{NF}$) is SNR matching, $\gamma=0$ ($t = \frac{\alpha}{|A|^2}$) is power matching, and $0< \gamma < 1$ ($t=c\cdot \text{NF}=\frac{\alpha}{|A|^2}$) is sensitivity matching. The result of setting $c\cdot \text{NF}=\frac{\alpha}{|A|^2}$ can be injected back into the expressions of $R_A'$ and $X_A'$ to get a second-order equation in $\gamma$ and a closed form solution for the optimal $Z_A'$ \cite{LehmeyerMatching}.

\section{Methodology}

The framework of \cite{LehmeyerMatching} optimizes the matching network for a fixed antenna. Here, we make the electrical size $ka$ of the Chu antenna an explicit variable and ask whether a minimum feasible size exists for a given specification $(\text{SNR}_\text{min}, V_\text{min})$. A lossless matching network can transform any antenna impedance to any $Z_A'$, so NF, which only depends on the antenna through $Z_A'$, does not depend on $ka$. The only size dependent terms are $1/R_A$ in \eqref{eq:squaredmaggain} and $\alpha$ in \eqref{eq:alpha}. Writing
\begin{equation}\label{eq:gofgamma}
    g = \mu^2R_A'\cdot\left|\frac{Z_L}{Z_L+Z_A'}\right|^2,\quad|A|^2=\frac{g}{R_A},
\end{equation}
the $1/R_A$ terms cancel in the sensitivity condition $c\cdot\text{NF}=\alpha/|A|^2$:
\begin{equation}\label{eq:factoredsizedepconditions}
    c\cdot \text{NF}=\frac{V_{min}^2}{4kT_A\Delta f g}.
\end{equation}
The optimal matching network therefore does not depend on the electrical size. We combine the size-dependent $\alpha$ and $R_A$ into the size-invariant
\begin{equation}\label{eq:sizeindependencemodalpha}
    \bar{\alpha}\triangleq \alpha\cdot R_A = \frac{V_\text{min}^2}{4kT_A\Delta f}
\end{equation}
The size-invariance only holds for a lossless antenna and network and without the bandwidth limitation of the Chu limit \cite{chu1948paper}. Efficiency and bandwidth set a minimum feasible size.

\subsection{Optimal Sensitivity Matched Network}\label{sensitivity-matched-network}

Inside the sensitivity matching region ($0<\gamma<1$), the balance condition 
\begin{equation}\label{eq:balancecondition}
    c\cdot\text{NF}(\gamma)=\bar{\alpha}/g
\end{equation}
determines the optimal weight. It reduces to a second-order equation in $\gamma$ \cite{LehmeyerMatching} whose coefficients we make explicit here. Each side of \eqref{eq:balancecondition} takes the form of a constant plus a term proportional to $1/R_A'$, weighted by $A_0=\bar{\alpha}/(\mu^2|Z_L|^2)$ for the power specification and $B_0=\frac{c\beta}{4kT_A}$ for the SNR specification. Both are independent of the antenna size. We split $\rho R_N = p+jq$ with $p=\Re \{\rho\}R_N$ and $q=\Im \{\rho\}R_N$, and define $S=R_N^2-q^2$ and $W=(q+X_L)^2$. The network solutions from \cite{LehmeyerMatching} then read
\begin{equation}\label{eq:compactnetworksolutions}
    \begin{aligned}
        & R_A'^2=\gamma S + (1-\gamma)R_L^2+\gamma(1-\gamma)W, \\
        & X_A'=\gamma q-(1-\gamma)X_L.
    \end{aligned}
\end{equation}
Expanding both sides of \eqref{eq:balancecondition}, multiplying through by $R_A'$, and substituting $R_A'^2$ from \eqref{eq:compactnetworksolutions} cancels $\gamma^2$ terms, leaving a linear relation in $R_A'$ and $\gamma$, where the coefficients collect the two requirement weights:
\begin{equation}\label{eq:PMKfactors}
\begin{aligned}
   P&=(c-2B_0p)-2A_0R_L, \\
   M&=A_0(S-R_L^2+W)+B_0(R_L^2+W-S),\\
   K&=2A_0R_L^2-B_0(S+R_L^2+W).
\end{aligned}
\end{equation}
Squaring the linear relation in $R_A'$ and $\gamma$ then substituting \eqref{eq:compactnetworksolutions} eliminates $R_A'$. Collecting terms in $\gamma$ yields
\begin{equation}\label{eq:gammaquadratic}
    \begin{aligned}
        & (M^2+P^2W)\gamma^2+(2MK-P^2(S-R_L^2+W))\gamma \\
        & \hspace{1cm}+(K^2-P^2R_L^2)=0,
    \end{aligned}
\end{equation}
The coefficients can be rewritten as $a_2=M^2+P^2W$, $a_1=2MK-P^2(S-R_L^2+W)$, and $a_0=K^2-P^2R_L^2$ to simplify the expression, yielding a quadratic equation in $\gamma$. The solution of this equation is the optimal sensitivity weight
\begin{equation}\label{eq:gammaquadraticequation}
    \gamma^\ast=\frac{-a_1\pm\sqrt{a_1^2-4a_2a_0}}{2a_2}.
\end{equation}
Squaring introduces an extraneous root that can also lie in $(0,1)$. The admissible root satisfies $\text{sgn} (P)=\text{sgn} (M\gamma^\ast +K)$. Both constraint functions are quadratic over linear in ($R_A',X_A'$) and therefore jointly convex, so the admissible root is globally optimal. The boundaries $\gamma^\ast=1$ and $\gamma^\ast=0$ mark the edges of the sensitivity region in the $(\text{SNR}_\text{min}, V_\text{min})$ plane \cite{LehmeyerMatching}. The coefficients depend only on the specification and LNA, and on the antenna through the size-invariant $\bar{\alpha}$, so the network design decouples from the antenna size.

\subsection{Effect of Antenna Losses}
Adding antenna loss imposes a lower bound on the feasible size for sensitivity matching. From the Chu antenna mode-dependent equivalent circuit model in \cite{chu1948paper}, an antenna can be modeled as an equivalent ladder circuit with input impedance $Z_A=R_A+jX_A$ terminated by a resistance $R_0$ equal to the far-field wave impedance of the mode and assigned the antenna noise temperature $T_A$. A loss resistance $R_\Omega$ is added in series referred to the terminal plane where $Z_A$ is defined, at temperature $T_p$. The impedance at the antenna port becomes $Z_A = R_A + R_\Omega + jX_A$, where $R_A$ denotes the radiation resistance. The analysis of Section II then applies with $R_A$ replaced by $R_A+R_\Omega$. The radiation efficiency is $\eta=R_A/(R_A+R_\Omega)$, and the loss enters through the following power-attenuation and noise-rise factors:
\begin{equation}\label{eq:lossfactors}
    \Lambda_S=\frac{R_A+R_\Omega}{R_A}=\frac{1}{\eta}, \qquad \Lambda_N=1+\frac{T_p}{T_A}\frac{R_\Omega}{R_A}
\end{equation}
Treating the loss as the first stage of a cascade, Friis' formula gives
\begin{equation}\label{eq:noisefigurecascade}
    \begin{aligned}
        & \text{NF}_\text{casc}=\Lambda_N+(\text{NF}-1)\Lambda_S \\
        & = \text{NF}+\frac{R_\Omega}{R_A}\left(\frac{T_p}{T_A}+\text{NF}-1 \right).
    \end{aligned}
\end{equation}  
and condition \eqref{eq:maxSNRalphaequation} becomes
\begin{equation}\label{eq:lossyoperating}
    \text{SNR}_\text{av} \ge \max \left(\text{SNR}_\text{min}\cdot\text{NF}_\text{casc},\;\frac{\bar{\alpha}}{g\cdot\eta}-\text{NF}_\text{casc}\right)
\end{equation}
Here, $\text{SNR}_\text{av} = \text{E}[|v_0|^2]/(4kT_A\Delta f R_A)$ is the available SNR at the antenna port from the link budget. TE$_1$ and TM$_1$ modes both have directivity of 1.5 at every $ka$, so a given incident field delivers the same available power, and we take $T_A=290$ K at every size. Hence, $\text{SNR}_\text{av}$ is independent of size. The right side of \eqref{eq:lossyoperating} is the required SNR $\text{SNR}_\text{req}$. At uniform temperature both branches scale by $1/\eta$, so \eqref{eq:balancecondition} and $\gamma^*$ are unchanged by loss and the size dependence is captured entirely by the efficiency. The remainder is the requirement of an ideal antenna, a floor set by the specification and the LNA:
\begin{equation}\label{eq:SNRreqideal}
    \begin{aligned}[b]
    \overline{\text{SNR}}_\text{req}&\triangleq
    \lim\limits_{R_\Omega \to 0}\text{SNR}_\text{req}\\
    &=\max \left(\text{SNR}_\text{min}\cdot\text{NF}(\gamma^\ast), \frac{\bar{\alpha}}{g}-\text{NF}(\gamma^\ast)\right).
    \end{aligned}
\end{equation}
At a sensitivity-matched operating point, the two branches are equal, and the floor reduces to $\overline{\text{SNR}}_\text{req}=\text{SNR}_\text{min}\cdot\text{NF}(\gamma^\ast)$, or the minimum SNR specification multiplied by the noise figure of an optimal sensitivity matched system. The required SNR then factors as
\begin{equation}\label{eq:factoredSNRreq}
    \text{SNR}_\text{req}(ka)=\frac{\overline{\text{SNR}}_\text{req}}{\eta(ka)}
\end{equation}
with all size dependence carried by the factor $1/\eta$.

Feasibility requires that $\text{SNR}_\text{av} > \overline{\text{SNR}}_\text{req}$ since a design that cannot satisfy the ideal-case requirement is infeasible at any size. When the SNR does exceed the floor, a natural measure of the surplus is the margin
\begin{equation}\label{eq:linkmargin}
    \chi\triangleq\frac{\text{SNR}_\text{av}}{\overline{\text{SNR}}_\text{req}}-1>0
\end{equation}

\noindent In decibels, $10\log_{10}(1+\chi)$ quantifies the link margin relative to the ideal-antenna reference in the budget calculation. The margin is fixed by the deployment and the specification before any antenna size is considered, and the minimum feasible size is the size at which the penalty exhausts the margin. The floor is approached as $ka\to\infty$ whenever $R_\Omega\ll R_0$.

\subsection{Bandwidth Limitation}
The quality factor of the dominant mode, $Q(ka)=(ka)^{-3}+(ka)^{-1}$ \cite{mclean1996reexamination}, limits the bandwidth available at a given size. A common standard used is the half-power bandwidth of the loaded resonance, which is $2/Q(ka)$ for a conjugate match \cite{yaghjian2005impedance}. A sensitivity-matched port is deliberately not conjugate matched, so the load reflected to the antenna differs from $R_A$ and the loaded bandwidth depends on the network. The specification must hold across the band for a network designed at $f_0$,
\begin{equation}\label{bandedge}
    \max_{|f-f_0|\le\Delta f/2}\;\text{SNR}_\text{req}(f)\le\text{SNR}_\text{av}
\end{equation}
with antenna impedance and matching network reactances evaluated at each frequency. A larger margin tolerates more mismatch at the band edges, so this limit depends on $\chi$. Here we use the simpler condition
\begin{equation}\label{eq:Qfloor}
    \frac{\Delta f}{f_0}\le\frac{1}{Q(ka)}=\frac{(ka)^3}{1+(ka)^2}\;\Longrightarrow\;ka_\text{BW}\approx\left(\frac{\Delta f}{f_0} \right)^{1/3}.
\end{equation}
which was verified numerically for a two-element L-network to be conservative for $\chi\ge1$. Using a larger network could widen the band up to the Bode--Fano limit \cite{bode1945network, fano1950theoretical}.

\subsection{Minimum Feasible Antenna Size}\label{sec:feasible-size}

In the lossless case, any antenna size could be matched with no limit on achievable sensitivity. In practice, this is not realistic as certain factors including efficiency and bandwidth impose major limitations on designs with small antennas. These limitations imply a minimum electrical size $ka_\text{min}$, which clamps the achievable sensitivity boundary and therefore the size that will result in a sensitivity-optimal design. The inner optimization fixes the matching network at the sensitivity optimum from Section \ref{sensitivity-matched-network}, leaving the electrical size $ka$ as the only free variable in the operating condition \eqref{eq:lossyoperating}. The margin $\chi$ imposes a minimum size due to loss $ka_\text{loss}$ fixed by the hardware and specification, and the fractional bandwidth sets $ka_\text{BW}$. The two conditions combined yields the following lemma.

\begin{lemma}
    At uniform temperature ($T_p=T_A$), the specification $(\text{SNR}_\text{min}, V_\text{min})$ with margin $\chi$ is feasible at electrical size $ka$ if and only if 
\begin{equation}\label{eq:minsizetheorem}
    ka \ge ka_\text{min}=\max(ka_\text{loss},ka_\text{BW}), 
\end{equation}
where the loss-limited size satisfies $R_A(ka_\text{loss})=R_\Omega/\chi$. 
Using \eqref{eq:factoredSNRreq}, the operating condition is given by
\begin{equation}\label{eq:lossbandwidthlinktheorem}
    \frac{\overline{\text{SNR}}_\text{req}}{\eta} \le \text{SNR}_\text{av} \iff \frac{1}{\eta} \le 1+\chi \iff \frac{R_\Omega}{R_A} \le \chi.
\end{equation}
Here, $R_A(ka)$ is strictly increasing on the electrically small domain for both modes, so the loss condition holds exactly for $ka\ge ka_\text{loss}$. $Q(ka)$ is strictly decreasing, so the bandwidth condition $Q(ka)\le f_0/\Delta f$ holds exactly for $ka\ge ka_\text{BW}$. Feasibility requires that both conditions are met. The minimum size is where the penalty $R_\Omega/R_A$ exhausts the margin $\chi$, unless the bandwidth limit is hit first. 
\end{lemma}

The loss-limited size follows in closed form from the $\text{TM}_1$ and $\text{TE}_1$ mode impedance expressions derived in \cite{chu1948paper} as
\begin{equation}\label{eq:kainversion}
    \begin{aligned}
        & ka_\text{loss}^{\text{TM}1} = \sqrt{\frac{R_A}{R_0-R_A}}, \\
        & ka_\text{loss}^{\text{TE}1} = \sqrt{\frac{-\frac{R_A}{R_0}+\sqrt{\frac{R_A}{R_0}(4-3\frac{R_A}{R_0})}}{2(1-\frac{R_A}{R_0})}}
    \end{aligned}
\end{equation}
where $R_A=R_\Omega/\chi$. In the electrically small regime, (\ref{eq:kainversion}) reduces to 
\begin{equation}\label{eq:scalinglaws}
    ka_\text{loss}^{\text{TM}1} \approx \left(\frac{R_\Omega}{\chi\cdot R_0}\right)^{1/2}, \qquad
    ka_\text{loss}^{\text{TE}1} \approx \left(\frac{R_\Omega}{\chi\cdot R_0}\right)^{1/4}
\end{equation}
The exponents quantify how each mode's minimum size responds to the link margin. On logarithmic scale, the $\text{TE}_1$ minimum size is half as sensitive to the margin as the $\text{TM}_1$ minimum. Halving the margin grows the minimum TM$_1$ size by a factor of $2^{1/2}$ but the minimum TE$_1$ size by only $2^{1/4}$. 

The closed-form corner $R_A(ka_\text{loss})=R_\Omega/\chi$ is exact at a uniform temperature, where both branches of \eqref{eq:lossyoperating} scale by the same factor $1/\eta$. However, when the system is affected by uneven temperature ($T_p\neq T_A$), the two branches scale differently and the factorization $\text{SNR}_\text{req}(ka)=\overline{\text{SNR}}_\text{req}/\eta$ no longer holds. The binding condition still remains linear in $R_A$, and setting the SNR branch of \eqref{eq:lossyoperating} equal to $\text{SNR}_\text{av}$ gives
\begin{equation}\label{eq:temperatureasymmetry}
    R_A(ka_\text{loss})=
    \frac{\text{SNR}_\text{min}\cdot\left(\frac{T_p}{T_A}+\text{NF}-1\right)}
    {\text{SNR}_\text{av}-\text{SNR}_\text{min}\cdot\text{NF}}R_\Omega,
\end{equation}
which reduces to $R_\Omega/\chi$ at $T_p=T_A$. This holds for warm loss ($T_p>T_A$) where the SNR branch binds at fixed $\gamma^*$; for cold loss the power branch binds instead. Uniform temperature is the best case unless $\gamma$ is re-optimized.

\section{Results and Discussions}

We use the measured LNA of \cite{LehmeyerMatching}: $\mu=6.3,\, \beta=2.6\cdot10^{-22} \textrm{A}^2/\textrm{Hz},\, R_N=20\,\Omega,\, \rho=-0.9-j0.127\,$ and $Z_L=153-j26\,\Omega$, with $V_\text{min}=7.16\,\mu \textrm{V}_\text{RMS}\,$($\alpha=640$ for a $50\,\Omega$ source), $\text{SNR}_\text{min}=10\, \textrm{dB}$ and $T_A=290\,\text{K}$. We take $f_0 = 500 \,\textrm{MHz}$ and $\Delta f=100\,\textrm{kHz}$ ($\Delta f/f_0 = 2\cdot10^{-4}$), representative of sub-GHz narrowband IoT links, with $R_0=376.7\,\Omega$, $R_\Omega=0.5\,\Omega$ at uniform temperature, and $\text{SNR}_\text{av}=23.6\,\text{dB}$.

With these parameters, \eqref{eq:gammaquadraticequation} gives $\gamma^\ast = 0.909$ and $Z_A'=50.6\,\Omega$, against $\gamma = 0.911$ and $Z_A'=50.1\,\Omega$ reported in \cite{LehmeyerMatching}. The resulting $\text{NF}(\gamma^\ast)=4.04\, \textrm{dB}$ is within $0.03\,\textrm{dB}$ of the $4.07\, \textrm{dB}$ measured there; for noise and power matching the same parameters give 3.48 and 6.23 dB, against 3.54 and 5.18 dB measured. Since the LNA parameters were extracted from the same amplifier, this shows consistency with \cite{LehmeyerMatching}. NF($\gamma^*$) sets the floor $\overline{\text{SNR}}_\text{req}=14.04\,\textrm{dB}$, so $\chi=8.1$.

\begin{figure}[t]
\vspace{-0.2cm}
\begin{minipage}[b]{0.98\linewidth}
  \centering
  \centerline{\includegraphics[scale=0.8]{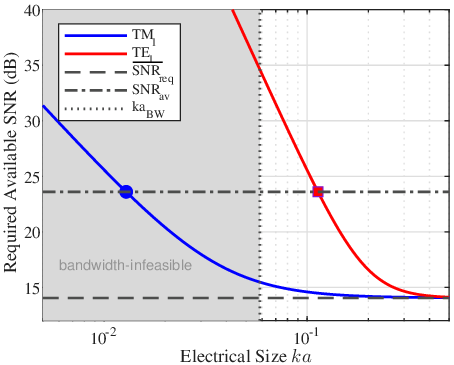}}
\end{minipage}
\vspace{-0.2cm}
\caption{Required available SNR versus electrical size $ka$ for both modes, with crossing points and the bandwidth limit visible.}
\label{fig:costvska}
\end{figure}

Fig. \ref{fig:costvska} plots the required SNR \eqref{eq:factoredSNRreq} against $ka$. Both curves approach the floor as $ka$ grows and rise as it shrinks, where the TE$_1$ curve has twice the logarithmic slope of TM$_1$. Their crossings with $\text{SNR}_\text{av}$ give $ka_\text{loss}=0.0128$ for TM$_1$ and 0.113 for TE$_1$. The TM$_1$ crossing lies below $ka_{BW}=0.0585$, so its minimum size is set by bandwidth, while that of TE$_1$ is set by loss.

\begin{figure}[t]
\vspace{-0.3cm}
\begin{minipage}[b]{0.98\linewidth}
  \centering
  \centerline{\includegraphics[scale=0.8]{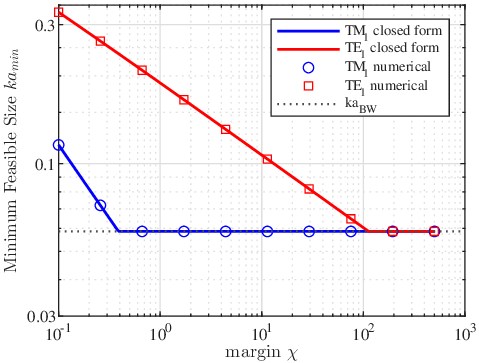}}
\end{minipage}
\vspace{-0.2cm}
\caption{Plot of minimum feasible size versus margin $\chi$ with closed form (lines) compared against numerical search (markers).}
\vspace{-0.4cm}
\label{fig:numericalcformcompare}
\end{figure}

Fig. \ref{fig:numericalcformcompare} repeats this over the margin. A numerical search of the same model, with $\gamma^*$ optimized and \eqref{eq:lossyoperating} evaluated without the factorization at each margin, agrees with \eqref{eq:kainversion} to floating-point precision over four decades, which verifies the inversion. The slopes visible in the plot follow \eqref{eq:scalinglaws}. Both modes plateau at $ka_\text{BW}$ at margins about 2.5 decades apart, which shows that the bandwidth limit is mode-independent but its onset is not. 

The margin also measures the benefit of sensitivity matching. Setting $\gamma=1$ (SNR matching) or $\gamma=0$ (power matching) raises the floor to 16.95 dB and 16.23 dB respectively, which reduces the margin from $\chi=8.1$ to 3.7 and 4.5, respectively. TM$_1$ remains clamped by $ka_\text{BW}$ under all three strategies at this specification, but sensitivity matching allows a TE$_1$ antenna 1.22 times smaller than SNR matching or 1.16 times smaller than power matching, with the same LNA and the same loss.

\section{Conclusion}
This work extends the sensitivity matching framework \cite{LehmeyerMatching} to Chu antennas using TM$_1$ and TE$_1$ mode equivalent circuits. For a lossless antenna and matching network at a single frequency, the optimization problem is size invariant. Antenna losses and the Chu limit set the lower size bound, and both bounds are closed form: the loss-limited size exactly spends the link margin $(R_A = R_\Omega / \chi)$, yielding mode-dependent scaling laws $\chi^{-1/2}$ for TM$_1$ and $\chi^{-1/4}$ for TE$_1$, combined with the bandwidth limit $ka_\text{min} = \max(ka_\text{loss}, ka_\text{BW})$. 

A fixed loss resistance was assumed to simplify the derivation. In practical antennas conductor loss typically grows with size, which steepens the scaling laws and increases the benefit of sensitivity matching, so the constant-loss model is conservative. The analysis also assumes an ideal lossless matching network. For electrically small antennas, the network's power dissipation grows as $Q_\text{ant} / Q_u$ and can exceed the antenna loss, in which case the network rather than the antenna sets the minimum size. Incorporating lossy matching networks and validating the limits with physics-based antenna models are the subject of ongoing work. 

\bibliographystyle{IEEEtran}
\bibliography{references.bib}    
\end{document}